\documentclass[%
 reprint,
 twoside,
 superscriptaddress,
 amsmath,amssymb,
 aps,
 pra,
 floatfix
]{revtex4-2}

\usepackage{graphicx}
\usepackage{enumitem}
\usepackage{hyperref}
\usepackage{bm}
\usepackage{xcolor}

\newcommand{\redEH}[1]{#1}   

\graphicspath{{./}{Figure/}}

\hypersetup{
    colorlinks=true,
    linkcolor=blue,
    citecolor=blue,
    urlcolor=blue
}

\newcommand{\be}{\begin{equation}}

\newcommand{\ee}{\end{equation}}
\newcommand{\bea}{\begin{eqnarray}}
\newcommand{\eea}{\end{eqnarray}}

\renewcommand{\tilde}{\widetilde}

\begin{document}

\title{Non-commutativity in a Berry-curvature quantum dot: Side jumps, chiral selection, and quantum speed limits}

\author{Yovan Fabiano Maitlen}
\email{yovanfabianomaitlen@gmail.com}
\affiliation{Research Center for Quantum Physics, National Research and Innovation Agency (BRIN), South Tangerang 15314, Indonesia}

\author{Lukas P. A. Krisna}
\affiliation{Research Center for Quantum Physics, National Research and Innovation Agency (BRIN), South Tangerang 15314, Indonesia}

\author{Eddwi Hesky Hasdeo}
\email{eddwi.hesky.hasdeo@brin.go.id}
\affiliation{Research Center for Quantum Physics, National Research and Innovation Agency (BRIN), South Tangerang 15314, Indonesia}

\date{\today}

\begin{abstract}
Non-commutativity (NC) of the spatial coordinates can be induced by Berry curvature $\bar\theta$, and NC of the momentum components by a magnetic field $\bar\gamma$. We model a Berry-curvature quantum dot by a two-dimensional non-commutative harmonic oscillator (NCHO) and study its side jumps and quantum speed limits. The spectrum of the NCHO coincides with that of a commutative Fock--Darwin model, or a rotating isotropic trap, with renormalized frequencies. Nevertheless, NC produces observable distinctions. The product of the two chiral frequencies becomes linear in the magnetic field, the chiral levels split at zero field with opposite signs in the two valleys, the orbits precess into rosettes even at zero field, and an impulsive force shifts the physical position by an instantaneous side jump proportional to $\bar\theta$. For pure chiral superpositions, the Mandelstam--Tamm, Margolus--Levitin, and quantum Fisher information (QFI) bounds coincide and are controlled independently by $\bar{\theta}$ and $\bar{\gamma}$. Comparing the NCHO with its spectrally identical commutative counterpart shows that a force acting on the physical position couples unequally to the two chiral modes. This chiral selection changes the relative strength of the two dipole absorption lines by approximately $2|\bar{\theta}|$ (about $12\%$ in graphene on hexagonal boron nitride) and persists in a valley-unpolarized dot. In a valley-polarized dot, it also changes the time-estimation QFI at equal deposited energy by a few percent, reaching $16\%$ as $|\bar{\theta}|\to 1$.
\end{abstract}

\maketitle

\section{Introduction}
\label{sec:intro}

In a non-commutative (NC) phase space, the two position components $\tilde{x}$ and $\tilde{y}$ fail to commute with each other, $[\tilde{x},\tilde{y}]\neq0$, and the two momentum components fail to commute with each other, $[\tilde{p}_x,\tilde{p}_y]\neq0$, while the position--momentum commutator keeps its canonical form. Such a phase space arises effectively in systems with magnetic fields, Berry curvature, and gauge fields~\cite{Nair2001,Smailagic2002,Bertolami2005}. In physical systems, these relations arise directly in specific phenomena: synthetic Landau levels and quantum Hall dynamics in ultracold atomic gases under synthetic gauge fields~\cite{Dalibard2011}, as well as the anomalous Hall and valley Hall effects in crystalline solids where momentum-space Berry curvature modifies intraband electron dynamics~\cite{Haldane1988,Chang1996,Sundaram1999,Xiao2010Berry}. For a constant Berry curvature $\boldsymbol{\Omega}(\mathbf{k})=\bar{\Omega}\hat{\mathbf{z}}$ in a uniform magnetic field $\mathbf{B}=B\hat{\mathbf{z}}$, the commutation relations of position and momentum can be written as~\cite{Duval2000,Duval2006,Xiao2010Berry,Dayi2002}
\begin{equation}
[\tilde{x}, \tilde{y}] = i\bar{\Omega}, \qquad [\tilde{p}_x, \tilde{p}_y] = i\hbar eB, \qquad [\tilde{r}_i, \tilde{p}_j] = i\hbar\delta_{ij}.
\label{eq:intro_nc}
\end{equation}
Here $i,j\in\{x,y\}$, and the index notation $(\tilde{r}_x,\tilde{r}_y)\equiv(\tilde{x},\tilde{y})$ is used whenever both position components are meant.

Adding an isotropic harmonic oscillator potential then yields a simple model for a gate-defined quantum dot in a gapped Dirac material, such as gapped graphene, graphene on hexagonal boron nitride (hBN), monolayer transition metal dichalcogenides (TMDs), and moir\'{e} superlattices~\cite{Xiao2007Valley,Trauzettel2007,Recher2009,Hunt2013,Xiao2012TMD,Kormanyos2014,Srivastava2015,Aivazian2015,Wu2019}. Applying a Foldy--Wouthuysen transformation to the massive Dirac Hamiltonian reduces the system to an effective single-band model, yielding the dimensionless curvature $\bar{\theta}=-\xi\hbar\omega_0/(2\Delta)$ in valley $\xi=\pm1$ (Sec.~\ref{subsec:spectrum} and Appendix~\ref{app:fw}).

In a system with zero Berry curvature, this problem reduces back to the standard Fock--Darwin problem, whose solutions are well known~\cite{Fock1928,Darwin1930,Kouwenhoven2001}. Solutions for non-commutative systems have previously been obtained using the Bopp shift transformation~\cite{Bopp1956,Nair2001,Smailagic2002}, while Dirac treatments of confined dots capture the associated pseudospin--orbit splitting~\cite{Recher2009,Kormanyos2014}. For unconfined wave packets, semiclassical dynamics produces an anomalous velocity and a transverse side jump under acceleration~\cite{Bliokh2005,Sinitsyn2006}. However, in a harmonic oscillator potential, these geometric terms compete with the restoring force. Because a magnetic field alone already splits the energy degeneracy, observing the splitting induced specifically by geometry requires comparing the system against the commutative Fock--Darwin case. Furthermore, quantum speed limits (QSLs)~\cite{Mandelstam1945Tamm,Margolus1998,Deffner2017} and quantum Fisher information (QFI)~\cite{Braunstein1994,Taddei2013,Pires2016} characterize the rate of state evolution in Hilbert-space geometry. While previous studies have investigated QSLs in harmonic traps by introducing anharmonic or nonlinear terms~\cite{Deffner2022}, quantum speed limits in non-commutative phase-space systems with a purely quadratic potential remain unexplored.

In this work, we employ a generalized Bopp shift to account for both non-commutative parameters simultaneously~\cite{Bopp1956,Nair2001,Smailagic2002,Dayi2002}, obtaining the chiral energy spectrum, normal modes, and gauge-invariant Heisenberg equations of motion. To separate Berry-curvature non-commutativity from ordinary magnetic splitting, we compare the NC dot with a spectrally identical commutative Fock--Darwin dot in both linear response (dipole absorption) and pulsed dynamics. For pure chiral superpositions, we compute the Mandelstam--Tamm, Margolus--Levitin, and QFI speed bounds. Because spectrum-dependent bounds cannot distinguish between the two isospectral Hamiltonians—the commutative Fock--Darwin and non-commutative dots—we prepare both systems in their ground states and apply the same impulsive force to their physical positions, then evaluate the resulting time-estimation QFI for the displaced Gaussian states~\cite{Pinel2013,Monras2013,Safranek2015}.

Within the validity domain $\bar{\theta}\bar{\gamma}<1$ of Eq.~\eqref{eq:intro_nc} (beyond which the Bopp-shift scaling factor $\kappa$ becomes complex and $\omega_-$ turns negative), our minimal algebra matches the Duval--Horv\'{a}thy (DH) brackets~\cite{Duval2000,Duval2006} to leading order in $\bar{\theta}\bar{\gamma}$, and its energy spectrum matches a renormalized Fock--Darwin dot or a rotating isotropic trap~\cite{Fetter2009,Cooper2008}. Still, non-commutativity produces a field-linear chiral frequency product, a valley-reversing zero-field splitting, rosette orbits, and a side jump $\Delta\tilde{Y}_{\mathrm{kin}}=\bar{\theta}\Delta\tilde{P}_x$. For pure chiral superpositions, the three speed bounds coincide and are tuned independently by $\bar{\theta}$ and $\bar{\gamma}$, canceling along $\bar{\gamma}=-\bar{\theta}$ and slowing one mode toward a flat band as $\bar{\theta}\bar{\gamma}\to 1^-$. Under an impulsive force on the physical position, unequal coupling to the two chiral modes alters the relative strength of the dipole absorption lines by about $2|\bar{\theta}|$ (surviving even in a valley-unpolarized dot) and shifts the equal-energy time-estimation QFI between $-9\%$ and $+16\%$ when valley polarized. In solid-state dots $|\bar{\theta}|\lesssim0.1$, with graphene on hBN giving the largest response, while rotating quantum gases can explore $\bar{\theta}\bar{\gamma}\sim1$.

The rest of this paper is structured as follows. Section~\ref{sec:model_dyn} gives the model, spectrum, Fock--Darwin mapping, and semiclassical motion. Section~\ref{sec:qsl_pure} covers the pure-state QSLs, Sec.~\ref{sec:kick} derives the chiral selection and its consequences for dipole absorption and the post-kick QFI, Sec.~\ref{sec:conclusion} concludes, and Appendices~\ref{app:nc_comm}--\ref{app:heis} contain the derivations.

\section{Model, Exact Spectrum, and Dynamics}
\label{sec:model_dyn}

\subsection{Hamiltonian and Bopp shift}
\label{subsec:bopp}

We consider a single-band electron near a band extremum (valley $+K$ or $-K$, labeled by $\xi=\pm1$)~\cite{Xiao2007Valley,Trauzettel2007,Kormanyos2014}, described by a parabolic dispersion with effective mass $m^*$. The electron is confined by an isotropic gate-defined harmonic potential $V = \frac{1}{2}m^*\omega_0^2 \hat{r}^2$ and subjected to a magnetic field along the $z$ direction, $\mathbf{B} = B\hat{\mathbf{z}}$. For this continuum description to hold, the lattice constant $a$ must be much smaller than both the confinement length $l_0 = \sqrt{\hbar/(m^*\omega_0)}$ and the magnetic length $l_B = \sqrt{\hbar/|eB|}$. This ensures that the electronic wave function spans many unit cells, allowing discrete lattice effects and intervalley scattering to be neglected. Furthermore, both the confinement and cyclotron energies must remain well below the band gap ($\hbar\omega_0, \hbar|\omega_c| \ll E_{\mathrm{gap}}$), suppressing interband transitions and justifying the single-band approximation. By the uncertainty principle, an electron confined within a radius $l_0$ exhibits a momentum spread $\Delta k \sim l_0^{-1}$ around the valley center. Because $l_0$ is sufficiently large, $\Delta k$ is narrow enough that the momentum variation of the Berry curvature $\boldsymbol{\Omega}(\mathbf{k})$ can be neglected, treating it as a constant $\bar{\Omega}\hat{\mathbf{z}}$ evaluated at the valley extremum~\cite{Chang1996,Sundaram1999,Xiao2010Berry}. The electron Hamiltonian takes the form
\begin{equation}
\hat{H} = \frac{\tilde{p}_x^2 + \tilde{p}_y^2}{2m^*} + \frac{1}{2}m^*\omega_0^2(\tilde{x}^2 + \tilde{y}^2),
\label{eq:ham_nc}
\end{equation}
where the kinematic momentum $\tilde{p}_i = \hat{p}_i - eA_i(\hat{\mathbf{r}})$ is introduced via minimal coupling with $e < 0$ and the symmetric gauge $\mathbf{A} = \frac{B}{2}(-\hat{y}, \hat{x}, 0)$, while the projected position $\tilde{r}_i = \hat{r}_i + \mathcal{A}_i(\hat{\mathbf{k}})$ contains the Berry connection $\boldsymbol{\mathcal{A}}$ that generates the constant Berry curvature $\bar{\Omega}$. Here $\hat{\mathbf{r}}=(\hat{x},\hat{y})$ and $\hat{\mathbf{p}}$ are canonical operators with $[\hat{r}_i,\hat{p}_j]=i\hbar\delta_{ij}$, and $\hat{\mathbf{k}}=\hat{\mathbf{p}}/\hbar$. Throughout, a tilde marks the physical position and kinematic momentum, which obey the non-commutative algebra, and a hat marks canonical operators. The operators $\tilde{r}_i$ and $\tilde{p}_i$ satisfy Eq.~\eqref{eq:intro_nc} (Appendix~\ref{app:nc_comm}). We make them dimensionless with the characteristic length $l_0$ and momentum $p_0 = \hbar/l_0$, i.e., $\tilde{R}_i = \tilde{r}_i/l_0$ and $\tilde{P}_i = \tilde{p}_i/p_0$, and write $(\tilde{R}_x,\tilde{R}_y)\equiv(\tilde{X},\tilde{Y})$. Uppercase letters denote dimensionless operators throughout. The Hamiltonian then takes the form
\begin{equation}
    \hat{H} = \hbar\omega_0 \hat{h}, \qquad \hat{h}=\frac{1}{2}\left( \tilde{P}_x^2 + \tilde{P}_y^2 + \tilde{X}^2 + \tilde{Y}^2 \right),
    \label{eq:scaled_H}
\end{equation}
with dimensionless commutators:
\begin{equation}
    [\tilde{X}, \tilde{Y}] = i\bar{\theta}, \qquad [\tilde{P}_x, \tilde{P}_y] = i\bar{\gamma}, \qquad [\tilde{R}_i, \tilde{P}_j] = i\delta_{ij},
    \label{eq:nc_dimless}
\end{equation}
obtained by dividing Eq.~\eqref{eq:intro_nc} by $l_0^2$, $p_0^2$, and $l_0p_0=\hbar$, where $\bar{\theta}=\bar{\Omega}/l_0^2$ and $\bar{\gamma}=\hbar eB/p_0^2=eB/(m^*\omega_0)=\omega_c/\omega_0$ are the dimensionless Berry curvature and magnetic field parameters, respectively. Since $e<0$, $\bar{\gamma}>0$ corresponds to a magnetic field along $-\hat{\mathbf{z}}$. Below, ``magnetic field'' refers to the signed parameter $\bar{\gamma}$.

When either $\bar{\theta}=0$ or $\bar{\gamma}=0$, an ordinary Bopp shift with $\kappa=1$ is sufficient to map $\hat{h}$ back onto commuting coordinates. However, because there are two non-commuting parameters present simultaneously ($\bar{\theta}\neq 0$ and $\bar{\gamma}\neq 0$), this naive Bopp shift cannot be used: setting $\kappa=1$ gives $[\tilde{R}_i,\tilde{P}_j]=i(1+\bar{\theta}\bar{\gamma}/4)\delta_{ij}$, which breaks the canonical commutation relation at order $\bar{\theta}\bar{\gamma}$. We therefore apply the generalized Bopp shift~\cite{Bopp1956,Nair2001,Smailagic2002,Dayi2002} onto dimensionless canonical operators $(\hat{R}_{x0},\hat{R}_{y0})\equiv(\hat{X}_0,\hat{Y}_0)$ and $(\hat{P}_{x0},\hat{P}_{y0})$, which obey $[\hat{R}_{i0},\hat{P}_{j0}]=i\delta_{ij}$ and commute otherwise. The shift takes the form
\begin{align}
    \tilde{X}   &= \kappa \hat{X}_0 - \frac{\bar{\theta}}{2 \kappa} \hat{P}_{y0}, &
    \tilde{Y}   &= \kappa \hat{Y}_0 + \frac{\bar{\theta}}{2 \kappa} \hat{P}_{x0}, \label{eq:bopp1} \\
    \tilde{P}_x &= \kappa \hat{P}_{x0} + \frac{\bar{\gamma}}{2 \kappa} \hat{Y}_0, &
    \tilde{P}_y &= \kappa \hat{P}_{y0} - \frac{\bar{\gamma}}{2 \kappa} \hat{X}_0, \label{eq:bopp2}
\end{align}
where deriving $\kappa$ from these generalized Bopp shift equations using Eq.~\eqref{eq:nc_dimless} gives (Appendix~\ref{app:kappa})
\begin{equation}
    \kappa^2 = \frac{1 + \sqrt{1 - \bar{\theta}\bar{\gamma}}}{2}.
    \label{eq:kappa_sq}
\end{equation}
Substituting Eqs.~\eqref{eq:bopp1}--\eqref{eq:bopp2} into Eq.~\eqref{eq:scaled_H} casts the dimensionless Hamiltonian into the canonical form (Appendix~\ref{app:diag})
\begin{equation}
     \hat{h} = \frac{\mu}{2} \hat{P}_0^2 + \frac{\nu}{2} \hat{R}_0^2 - \frac{\bar{\theta} + \bar{\gamma}}{2}\, \hat{L}_z,
     \label{eq:h_canonical}
\end{equation}
where $\mu = \kappa^2 + \bar{\theta}^2/(4\kappa^2)$, $\nu = \kappa^2 + \bar{\gamma}^2/(4\kappa^2)$, $\hat{R}_0^2 = \hat{X}_0^2 + \hat{Y}_0^2$, $\hat{P}_0^2 = \hat{P}_{x0}^2 + \hat{P}_{y0}^2$, and $\hat{L}_z = \hat{X}_0\hat{P}_{y0} - \hat{Y}_0\hat{P}_{x0}$ is the canonical angular momentum. Introducing stretched bosonic operators parameterized by $\eta = (\nu/\mu)^{1/4}$ and forming the right- and left-chiral ladder operators $\hat{a}_{R,L}$ (with $\hat{N}_R - \hat{N}_L = \hat{L}_z$) diagonalizes $\hat{h}$ (Appendix~\ref{app:diag}).

\subsection{Spectrum, Fock--Darwin correspondence, and validity domain}
\label{subsec:spectrum}

\begin{figure}[t]
    \centering
    \includegraphics{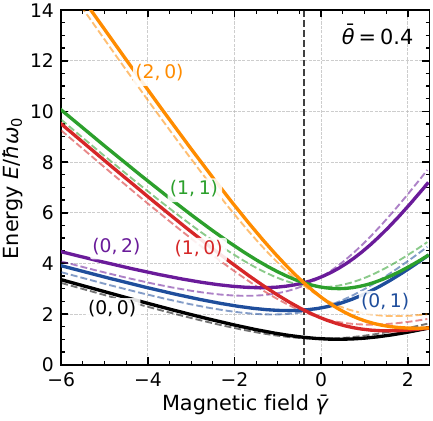}
    \caption{Dimensionless energy spectrum $E/(\hbar\omega_0)$ as a function of $\bar{\gamma}$ at $\bar{\theta}=0.4$ in the validity regime $\bar{\theta}\bar{\gamma}<1$. Colored solid curves show the exact energy levels obtained from the generalized Bopp shift, whereas dashed curves show the result of the naive Bopp shift with $\kappa=1$. The vertical dashed line marks the compensation line $\bar{\gamma}=-\bar{\theta}$, where the zero-field splitting closes. As $\bar{\gamma}\to 2.5^-$, $\omega_-\to 0^+$, the flat-band limit of the minimal algebra.}
    \label{fig:energy_plot}
\end{figure}

From the Hamiltonian above, we obtain the energy eigenvalues
\begin{equation}
    E_{N_R, N_L} = \hbar\omega_0 \big[ \omega_- N_R + \omega_+ N_L + \Omega_{\mathrm{eff}} \big], \qquad \omega_\pm=\Omega_{\mathrm{eff}}\pm\omega_L,
    \label{eq:energy}
\end{equation}
with $N_R, N_L = 0, 1, 2, \dots$ and dimensionless frequencies (in units of $\omega_0$)
\begin{equation}
    \Omega_{\mathrm{eff}} = \sqrt{1 + \frac{(\bar{\theta} - \bar{\gamma})^2}{4}}, \qquad \omega_L = \frac{\bar{\theta} + \bar{\gamma}}{2}.
    \label{eq:Omega_omegaL}
\end{equation}
The chiral frequencies satisfy
\begin{equation}
    \omega_+ \omega_- = 1 - \bar{\theta}\bar{\gamma}, \qquad \omega_+-\omega_-=\bar{\theta}+\bar{\gamma}.
    \label{eq:omega_prod}
\end{equation}

When $\bar{\theta}=0$, the product $\omega_+\omega_-=1$ at all magnetic fields, reducing Eq.~\eqref{eq:energy} to the standard Fock--Darwin spectrum~\cite{Fock1928,Darwin1930,Kouwenhoven2001}. Here, however, the spectrum depends not only on $\bar{\gamma}$ but also on $\bar{\theta}$: for $\bar{\theta}\neq 0$, the product $\omega_+\omega_-$ increases when $\bar{\theta}\bar{\gamma}<0$ and approaches zero as $\bar{\theta}\bar{\gamma}\to 1^-$. By Eq.~\eqref{eq:omega_prod}, for any $\bar{\theta}\bar{\gamma}<1$ the spectrum is equivalent to that of an ordinary Fock--Darwin dot with confinement frequency $\omega_0\sqrt{1-\bar{\theta}\bar{\gamma}}$ and cyclotron frequency $\omega_0(\bar{\theta}+\bar{\gamma})$, or an isotropic trap of frequency $\omega_0\Omega_{\mathrm{eff}}$ rotating at $\omega_0\omega_L$~\cite{Fetter2009}. Still, two features set the NC dot apart from a standard Fock--Darwin dot: at $B=0$ the chiral levels remain split by $\hbar\omega_0\bar{\theta}$ with opposite signs in the two valleys, and $\omega_+\omega_-$ varies linearly with $B$ rather than staying constant.

Figure~\ref{fig:energy_plot} shows the energy spectrum at $\bar{\theta}=0.4$. When we set $\bar{\gamma}=-\bar{\theta}$ (vertical black dashed line), the real magnetic field cancels the effective magnetic field from the Berry curvature along this compensation line, giving $\omega_L=0$ and closing the zero-field splitting between $|1,0\rangle$ and $|0,1\rangle$ at $\omega_\pm=\sqrt{1+\bar{\theta}^2}$. Near the edge of a massive Dirac band ($E\ll E_{\mathrm{gap}}$, where the dispersion is parabolic with mass $m^*$), $\bar{\theta}=-\xi\hbar\omega_0/(2\Delta)$; therefore, the zero-field splitting $(\hbar\omega_0)^2/(2\Delta)$ matches the pseudospin--orbit term of the Dirac equation (Appendix~\ref{app:fw}). A higher-order correction lies outside our algebra and is neglected (Appendix~\ref{app:fw}). Because the real magnetic field and the Berry curvature play symmetric roles in $\hat{h}$, both $(\bar{\theta}-\bar{\gamma})^2$ and $\bar{\theta}+\bar{\gamma}$ in Eq.~\eqref{eq:Omega_omegaL} are invariant under $\bar{\theta}\leftrightarrow\bar{\gamma}$, giving $E_{N_R,N_L}(\bar{\theta},\bar{\gamma})=E_{N_R,N_L}(\bar{\gamma},\bar{\theta})$ via the canonical rotation $(\tilde{X},\tilde{Y})\to(\tilde{P}_x,\tilde{P}_y)$ and $(\tilde{P}_x,\tilde{P}_y)\to(-\tilde{X},-\tilde{Y})$. Under time reversal, flipping the signs of $(\bar{\theta},\bar{\gamma})$ and exchanging the $\pm K$ valleys ($\xi=\pm 1$) yields $E_{N_R,N_L}(-\bar{\theta},-\bar{\gamma})=E_{N_L,N_R}(\bar{\theta},\bar{\gamma})$.

As $\bar{\theta}\bar{\gamma}\to 1^-$ with $\bar{\theta},\bar{\gamma}>0$ (for electrons, $\mathbf{B}$ antiparallel to $\boldsymbol{\Omega}(\mathbf{k})$), $\omega_-\to 0^+$ while $\omega_+\to 2\Omega_{\mathrm{eff}}$. Consequently, $E_{N_R,N_L}\to\hbar\omega_0\Omega_{\mathrm{eff}}(2N_L+1)$ becomes independent of $N_R$, collapsing the $N_L=0$ and $N_L=1$ ladders onto flat bands at $\hbar\omega_0\Omega_{\mathrm{eff}}$ and $3\hbar\omega_0\Omega_{\mathrm{eff}}$ (for $\bar{\theta},\bar{\gamma}<0$, $\omega_+\to 0^+$ instead). Because $\kappa^2$ in Eq.~\eqref{eq:kappa_sq} contains $\sqrt{1-\bar{\theta}\bar{\gamma}}$, the expression under the square root turns negative for $\bar{\theta}\bar{\gamma}>1$; $\kappa^2$ becomes complex, the Bopp-shifted operators cease to be Hermitian, and Eq.~\eqref{eq:energy} gives $\omega_-<0$. Physically, $1-\bar{\theta}\bar{\gamma}=1-(e/\hbar)\mathbf{B}\cdot\boldsymbol{\Omega}(\mathbf{k})$ is the semiclassical Jacobian modifying the phase-space density of states, $d\mathbf{r}\,d\mathbf{p}/(2\pi\hbar)^2 \to (1-\bar{\theta}\bar{\gamma})\,d\mathbf{r}\,d\mathbf{p}/(2\pi\hbar)^2$~\cite{Chang1996,Sundaram1999,Xiao2010Berry}, and its sign change signals the breakdown of the single-band approximation. We therefore restrict our analysis to $\bar{\theta}\bar{\gamma}<1$.

With $E_{\mathrm{gap}}=2\Delta$, the large-gap expansion gives $|\bar{\theta}|=\hbar\omega_0/E_{\mathrm{gap}}$ and $|\bar{\theta}\bar{\gamma}|=\hbar\omega_c/E_{\mathrm{gap}}$. Two materials bracket the solid-state regime. In a MoS$_2$ dot ($m^*\approx0.5\,m_e$, $E_{\mathrm{gap}}\approx1.7$~eV, $\hbar\omega_0=2$~meV, with $|\bar{\gamma}|=1$ at $|B|\approx 8.6$~T), $B=10$~T gives $|\bar{\theta}|\approx|\bar{\theta}\bar{\gamma}|\approx10^{-3}$ and a zero-field splitting of $\approx2~\mu$eV. In graphene on hBN ($E_{\mathrm{gap}}\approx30$~meV~\cite{Hunt2013}), the splitting is $\approx0.13$~meV at $\hbar\omega_0=2$~meV, and the large band-edge curvature brings $\bar{\theta}\bar{\gamma}=|eB|\bar{\Omega}/\hbar$ to unity at $B\approx0.7$~T (the compensation line $\bar{\gamma}=-\bar{\theta}$ therefore lies at sub-tesla fields). At that field, however, $\hbar\omega_c\approx E_{\mathrm{gap}}$ and the single-band picture breaks down. In crystals, $\bar{\theta}\bar{\gamma}\to1$ therefore marks the limit of the model rather than an accessible flat band. By contrast, $\bar{\theta}\bar{\gamma}\sim1$ is routinely reached in rotating quantum gases, where rotation above $99\%$ of the trap frequency~\cite{Schweikhard2004} and the lowest Landau level~\cite{Fletcher2021} have been demonstrated. Along $\bar{\theta}=\bar{\gamma}$, the rotating-trap correspondence gives $\Omega_{\mathrm{rot}}/\omega_{\mathrm{trap}}=\bar{\theta}$.

The minimal algebra of Eq.~\eqref{eq:intro_nc} matches the DH algebra~\cite{Duval2000,Duval2006,Xiao2010Berry} with $\hbar$ rescaled by $D=1-\bar{\theta}\bar{\gamma}$; as a result, all energies differ by a factor of $D$ (Appendix~\ref{app:nc_comm}) and agree to leading order in $\bar{\theta}\bar{\gamma}$. We use the minimal algebra because it is controlled in the solid-state regime $\bar{\theta}\bar{\gamma}\ll1$ and preserves $[\tilde{R}_i,\tilde{P}_j]=i\delta_{ij}$. An impulsive force therefore shifts $\tilde{P}_x$ by exactly the transferred impulse. Features near $\bar{\theta}\bar{\gamma}\to1$, including the flat band, are specific to this algebra. The model treats a single valley ($\xi=\pm 1$, corresponding to $\pm K$) and omits spin. The opposite valley follows from $\xi\to-\xi$; spin and valley Zeeman energies (Appendix~\ref{app:fw}) shift entire ladders without altering $\omega_\pm$, and intervalley or spin-flip mixing is neglected. Because $\bar{\theta}$ changes sign with $\xi$, any observable odd in $\bar{\theta}$ cancels when both valleys are equally populated and requires valley polarization, such as a single-valley ground state selected by valley Zeeman splitting or optical valley pumping in TMDs~\cite{Xiao2012TMD,Srivastava2015,Aivazian2015}. The dipole line strengths in Sec.~\ref{subsec:dipole} are an exception because the two lines are resolved by frequency rather than chirality.

\subsection{Wavepacket dynamics and side jump}
\label{subsec:semiclassical}

Because $\hat{h}$ is quadratic, coherent-state expectation values follow the classical equations of motion via Ehrenfest's theorem, allowing us to track semiclassical wavepacket trajectories. While the canonical coordinates $(\hat{X}_0,\hat{Y}_0)$ satisfy the same second-order equation (Appendix~\ref{app:heis}), they depend on the gauge and the Bopp shift, whereas $(\tilde{X},\tilde{Y})$ and $(\tilde{P}_x,\tilde{P}_y)$ are gauge invariant; we therefore track $(\langle\tilde{X}\rangle,\langle\tilde{Y}\rangle)$. In dimensionless time $\tau=\omega_0t$, the Heisenberg equations $\dot{\hat{Q}}=i[\hat{h},\hat{Q}]$ with Eq.~\eqref{eq:nc_dimless} give $\dot{\tilde{X}}=\tilde{P}_x+\bar{\theta}\tilde{Y}$ and $\dot{\tilde{Y}}=\tilde{P}_y-\bar{\theta}\tilde{X}$, where the $\bar{\theta}$ terms represent the anomalous velocity~\cite{Sundaram1999,Xiao2010Berry}, alongside $\dot{\tilde{P}}_x=-\tilde{X}+\bar{\gamma}\tilde{P}_y$ and $\dot{\tilde{P}}_y=-\tilde{Y}-\bar{\gamma}\tilde{P}_x$, where the $\bar{\gamma}$ terms give the magnetic Lorentz force. Eliminating the momenta yields $\ddot{\tilde{X}}=-(1-\bar{\theta}\bar{\gamma})\tilde{X}+(\bar{\theta}+\bar{\gamma})\dot{\tilde{Y}}$ and $\ddot{\tilde{Y}}=-(1-\bar{\theta}\bar{\gamma})\tilde{Y}-(\bar{\theta}+\bar{\gamma})\dot{\tilde{X}}$, which combine in $\tilde{Z}=\tilde{X}+i\tilde{Y}$ into
\begin{equation}
    \ddot{\tilde{Z}} + i(\bar{\theta}+\bar{\gamma})\dot{\tilde{Z}} + (1-\bar{\theta}\bar{\gamma})\tilde{Z} = 0, \qquad \tilde{Z}=\tilde{X}+i\tilde{Y}.
    \label{eq:phys_accel}
\end{equation}
The characteristic equation $\nu^2+2\omega_L\nu-(1-\bar{\theta}\bar{\gamma})=0$ has roots $\nu_R=+\omega_-$ and $\nu_L=-\omega_+$, leading to
\begin{equation}
    \langle\tilde{Z}(\tau)\rangle = \mathcal{C}_R e^{+i\omega_-\tau} + \mathcal{C}_L e^{-i\omega_+\tau}.
    \label{eq:chiral_circulation}
\end{equation}
A wavepacket in a single chiral mode thus circulates at $\omega_-$ or $\omega_+$, the same frequencies that set its quantum speed in Sec.~\ref{sec:qsl_pure}.

\begin{figure}[t]
    \centering
    \includegraphics{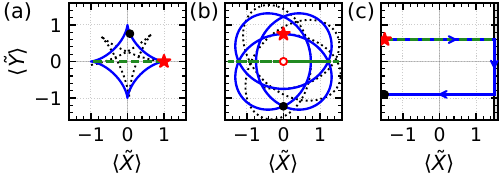}
    \caption{Trajectories of the physical position $(\langle\tilde{X}\rangle,\langle\tilde{Y}\rangle)$ in the non-commutative space at $\bar{\theta}=\bar{\gamma}=0.5$. Green dashed curves denote the commutative case ($\bar{\theta}=\bar{\gamma}=0$), blue curves denote the NC case (closed over $0\le\tau\le4\pi$), black dotted curves in (a) and (b) denote the NC case at zero field ($\bar{\theta}=0.5$, $\bar{\gamma}=0$, shown for $0\le\tau\le4\pi$), and the red star and black dot mark the initial state and the final state of the zero-field curve at $\tau=4\pi$. (a) Release from rest at $(1,0)$, producing a four-cusped hypocycloid ($\omega_+/\omega_-=3$) for the blue curve. (b) Impulse $\Delta\tilde{P}_x=1.5$ applied from rest at the origin. The step from the open circle (origin) to the red star is the side jump $\Delta\tilde{Y}_{\mathrm{kin}}=\bar{\theta}\Delta\tilde{P}_x=0.75$ [Eq.~\eqref{eq:side_jump_kin}], after which the particle traces a closed orbit ($\omega_+/\omega_-=3$, blue curve) or an open precessing ellipse to the black dot ($\bar{\gamma}=0$, black dotted curve). (c) Schematic reflection at a hard wall at $\tilde{X}=1.5$ with $\Delta\tilde{P}_x=-3$, yielding $\Delta\tilde{Y}_{\mathrm{kin}}=-1.5$.}
    \label{fig:trajectories}
\end{figure}

Figure~\ref{fig:trajectories} plots the physical position trajectories $(\langle\tilde{X}\rangle,\langle\tilde{Y}\rangle)$ at the symmetric point $\bar{\theta}=\bar{\gamma}=0.5$. In panel~(a), releasing the electron from rest at $\langle\tilde{Z}\rangle=1$ excites both the right-handed mode $\mathcal{C}_R=\omega_+/(2\Omega_{\mathrm{eff}})$ and the left-handed mode $\mathcal{C}_L=\omega_-/(2\Omega_{\mathrm{eff}})$. Because the frequency ratio is $\omega_+/\omega_-=3$, the precessing rosette closes into a four-cusped hypocycloid with zero-velocity cusps. In panel~(b), for a force pulse much shorter than the trap period ($\tau_{\mathrm{pulse}}\ll 1/\omega_\pm$), the impulse can be modeled as a Dirac delta function $F_x(\tau)=\Delta\tilde{P}_x\delta(\tau)$ coupled through $-F_x\tilde{X}$. Because the spatial coordinates do not commute ($[\tilde{X},\tilde{Y}]=i\bar{\theta}$), this $x$-directed kick couples into the transverse motion and adds the anomalous velocity term $i[-F_x\tilde{X},\tilde{Y}]=\bar{\theta}F_x$ to $\dot{\tilde{Y}}$~\cite{Bliokh2005,Sinitsyn2006}; integrating this rate across the delta pulse produces an abrupt, step-like shift given by the kinematic side jump
\begin{equation}
    \Delta\tilde{Y}_{\mathrm{kin}} = \bar{\theta}\,\Delta\tilde{P}_x .
    \label{eq:side_jump_kin}
\end{equation}
In physical units this displacement is $\bar{\Omega}\,\Delta\tilde{p}_x/\hbar$. For a unit kick $\Delta\tilde{p}_x=p_0=\hbar/l_0$, it reaches $\bar{\Omega}/l_0\approx8$~nm in graphene on hBN ($l_0\approx120$~nm at $\hbar\omega_0=2$~meV) and $\approx0.01$~nm in MoS$_2$ ($l_0\approx9$~nm). In Bopp variables, the kick shifts $\Delta\hat{P}_{x0}=\kappa\Delta\tilde{P}_x$ and $\Delta\hat{Y}_0=(\bar{\theta}/2\kappa)\Delta\tilde{P}_x$, which recombine via Eq.~\eqref{eq:bopp1} into Eq.~\eqref{eq:side_jump_kin}. In Fig.~\ref{fig:trajectories}(b), this jump ($\bar{\theta}\Delta\tilde{P}_x=0.75$) carries the electron from the origin (open circle) to the red star, from which it traces a closed orbit ($\omega_+/\omega_-=3$) back to the red star. Panel~(c) sketches elastic reflection from a hard wall at $\tilde{X}=1.5$: reversing $\tilde{P}_x$ gives $\Delta\tilde{Y}_{\mathrm{kin}}=-2\bar{\theta}\tilde{P}_{x,\mathrm{in}}$ due to the non-commuting spatial coordinates at the boundary. Because the barrier is external to $\hat{h}$, panel~(c) is schematic; it assumes coupling to $\tilde{X}$ (coupling to $\hat{X}_0$ gives $\Delta\tilde{Y}_{\mathrm{kin}}=-\bar{\theta}\tilde{P}_{x,\mathrm{in}}/\kappa^2$) and an impact time much shorter than $1/\omega_\pm$, which makes the trap force negligible during reflection. 

The same features survive at zero magnetic field [black dotted curves in Figs.~\ref{fig:trajectories}(a) and \ref{fig:trajectories}(b)], where they contrast with a Fock--Darwin dot. Factoring $e^{-i\omega_L\tau}$ out of Eq.~\eqref{eq:chiral_circulation} shows that every orbit is an ellipse precessing at the angular frequency $\omega_L=(\bar{\theta}+\bar{\gamma})/2$. A commutative dot at $B=0$ has $\omega_+=\omega_-=1$ and $\omega_L=0$. Released from rest, it oscillates along a fixed line through its starting point, and a kick at the origin makes it oscillate along the kick direction. For $\bar{\gamma}=0$ and $\bar{\theta}\neq0$, the NC dot instead has $\omega_\pm=\sqrt{1+\bar{\theta}^2/4}\pm\bar{\theta}/2$ and $\omega_L=\bar{\theta}/2$. The release in panel~(a) then traces a rosette (black dotted curve), which closes only when $\omega_+/\omega_-$ is rational. The kick in panel~(b) still produces the side jump of Eq.~\eqref{eq:side_jump_kin}, which does not depend on $\bar{\gamma}$, and the subsequent orbit is a precessing ellipse (black dotted curve). A Fock--Darwin dot needs a magnetic field to produce rosettes and never produces a side jump. At $B=0$, both features are therefore signatures of non-commutativity alone. When $\bar{\theta}=0$, both transverse jumps vanish and the motion reduces to the standard commutative trajectories (shown as the green dashed curves for $\bar{\theta}=\bar{\gamma}=0$).

\section{Quantum Speed Limits}
\label{sec:qsl_pure}

Quantum speed limits bound the minimum time required for a quantum state to evolve into an orthogonal state, governed by either its energy variance (the Mandelstam--Tamm bound) or its mean energy above the ground state (the Margolus--Levitin bound)~\cite{Mandelstam1945Tamm,Margolus1998,Giovannetti2003,Deffner2017}. In the NC dot, both quantities are set by the chiral frequencies $\omega_\pm$, which depend on the two parameters $\bar{\theta}$ and $\bar{\gamma}$. Because this spectrum coincides with that of a Fock--Darwin dot or a rotating isotropic trap (Sec.~\ref{subsec:spectrum}), the same speed bounds apply to those commutative systems; in particular, a rotating quantum gas with trap frequency $\omega_0\Omega_{\mathrm{eff}}$ and rotation frequency $\omega_0\omega_L$ realizes these exact speeds, including the $\bar{\theta}\bar{\gamma}\sim 1$ regime inaccessible in crystals. Consequently, spectrum-based speed limits alone cannot distinguish non-commutativity from magnetic fields or rotation; dynamical signatures beyond the spectrum are examined in Sec.~\ref{sec:kick}.

For a pure state evolving under a static Hamiltonian, the orthogonalization time obeys $t_{\mathrm{orth}}\ge\max\{t_{\mathrm{MT}},t_{\mathrm{ML}}\}$, with $t_{\mathrm{MT}}=\pi\hbar/(2\Delta E)$ and $t_{\mathrm{ML}}=\pi\hbar/[2(\langle\hat{H}\rangle-E_{0,0})]$. Defining the quantum speed $v\equiv\Delta E/\hbar$, we consider the equally weighted chiral superpositions
\begin{equation}
    |\psi_\pm\rangle = \tfrac{1}{\sqrt{2}} \big( |0, 0\rangle + |\chi_\pm\rangle \big), \qquad |\chi_+\rangle=|0,1\rangle,\ |\chi_-\rangle=|1,0\rangle .
    \label{eq:psi_pm}
\end{equation}
Here $\Delta E=\langle\hat{H}\rangle-E_{0,0}=\frac{1}{2}\hbar\omega_0\omega_\pm$, half the spacing between the two levels. Both bounds therefore coincide at $t_{\mathrm{MT}}=t_{\mathrm{ML}}=\pi/(\omega_0\omega_\pm)$. Under unitary pure-state evolution, the Bures metric reduces to the Fubini--Study line element $ds^2=\frac{1}{4}\mathcal{F}_Q\,dt^2$ with $\mathcal{F}_Q=4(\Delta E)^2/\hbar^2$. The geometric speed $\frac{1}{2}\sqrt{\mathcal{F}_Q}$ therefore also equals $v$~\cite{Braunstein1994,Taddei2013,Pires2016}. The resulting chiral speeds are
\begin{equation}
    v_\pm = v_0(\Omega_{\mathrm{eff}}\pm\omega_L), \qquad v_0=\tfrac{1}{2}\omega_0,
    \label{eq:v_NC}
\end{equation}
where $v_0$ is the zero-field speed of the commutative dot.

\begin{figure*}[t]
    \centering
    \includegraphics{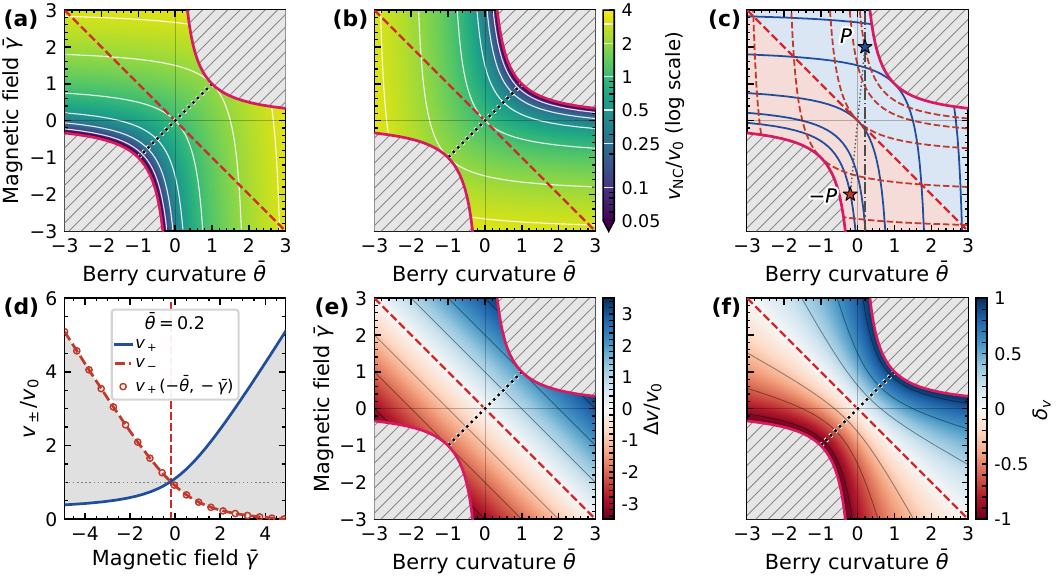}
    \caption{Quantum speed limits mapped over the $(\bar{\theta},\bar{\gamma})$ plane within the valid regime $\bar{\theta}\bar{\gamma}<1$, with hatched regions indicating the invalid regime ($\bar{\theta}\bar{\gamma}\ge 1$). (a) Logarithmic color map of $v_+/v_0=\Omega_{\mathrm{eff}}+\omega_L$ for the left-chiral state $|\psi_+\rangle$, with white contour lines. (b) Corresponding logarithmic color map of $v_-/v_0=\Omega_{\mathrm{eff}}-\omega_L$ for the right-chiral state $|\psi_-\rangle$. (c) Overlaid contours of $v_+$ (solid blue) and $v_-$ (dashed red) illustrating the mirror symmetry between $\pm P$, with shading marking the faster chiral mode. (d) Magnetic-field slice at $\bar{\theta}=0.2$, where open circles plotting $v_+(-\bar{\theta},-\bar{\gamma})$ fall directly onto $v_-$, confirming the valley-and-field inversion symmetry. (e) Speed splitting $\Delta v/v_0=\bar{\theta}+\bar{\gamma}$ and (f) relative asymmetry $\delta_v=\omega_L/\Omega_{\mathrm{eff}}$ over the $(\bar{\theta},\bar{\gamma})$ plane. The red dashed line marks the compensation line $\bar{\gamma}=-\bar{\theta}$, the black dotted line marks the balanced line $\bar{\theta}=\bar{\gamma}$, and the magenta curve denotes the validity boundary $\bar{\theta}\bar{\gamma}=1$.}
    \label{fig:NCQSL}
\end{figure*}

\redEH{Figures~\ref{fig:NCQSL}(a) and \ref{fig:NCQSL}(b) map $v_+/v_0$ and $v_-/v_0$, respectively, over the $(\bar{\theta},\bar{\gamma})$ plane on a logarithmic scale with white iso-speed contours, bounded by the magenta hyperbola $\bar{\theta}\bar{\gamma}=1$ that separates the valid domain from the hatched invalid regions. Near this validity boundary, $v_-$ approaches zero for $\bar{\theta},\bar{\gamma}>0$, whereas $v_+$ approaches zero for $\bar{\theta},\bar{\gamma}<0$.} The Berry curvature and magnetic field act as independent controls over $\bar{\theta}\bar{\gamma}<1$: the splitting $\Delta v/v_0=(v_+-v_-)/v_0=\bar{\theta}+\bar{\gamma}$ depends solely on their sum, whereas
\begin{equation}
    \frac{v_+v_-}{v_0^2} = 1 - \bar{\theta}\bar{\gamma}
    \label{eq:speed_product}
\end{equation}
depends solely on their product. \redEH{Figure~\ref{fig:NCQSL}(e) shows the splitting $\Delta v/v_0=\bar{\theta}+\bar{\gamma}$, which is constant along lines parallel to the compensation line $\bar{\gamma}=-\bar{\theta}$ and vanishes on it. Figure~\ref{fig:NCQSL}(f) shows the relative asymmetry
\begin{equation}
    \delta_v\equiv\frac{v_+-v_-}{v_++v_-}=\frac{\omega_L}{\Omega_{\mathrm{eff}}},
    \label{eq:delta_v}
\end{equation}
which compares the splitting with the mean speed. It vanishes on the compensation line and approaches $\pm1$ at the validity boundary, where one chiral speed goes to zero.} As $\bar{\theta}\bar{\gamma}\to 1^-$, the right-chiral speed $v_-$ vanishes in the minimal algebra (Appendix~\ref{app:nc_comm}). \redEH{Figure~\ref{fig:NCQSL}(c) overlays the contours of both speeds (with the vertical dash-dotted line marking the $\bar{\theta}=0.2$ slice), and its shading marks the faster mode on each side of the compensation line.} Across the compensation line $\bar{\gamma}=-\bar{\theta}$, the faster mode switches between $|\psi_+\rangle$ (above) and $|\psi_-\rangle$ (below), with $v_-(\bar{\theta},\bar{\gamma})=v_+(-\bar{\theta},-\bar{\gamma})$; for example, at $P=(0.2,2.0)$ in Fig.~\ref{fig:NCQSL}(c) we find $v_+/v_0\approx2.45$ and $v_-/v_0\approx0.25$, with the values interchanged at $-P=(-0.2,-2.0)$, while along the $\bar{\theta}=0.2$ slice in Fig.~\ref{fig:NCQSL}(d) $v_-$ exceeds $v_+$ for $\bar{\gamma}<-0.2$ and the two speeds cross at $\bar{\gamma}=-0.2$ with $v_\pm/v_0=\sqrt{1.04}\approx1.02$ (just above the zero-field commutative reference $v_\pm/v_0=1$) before $v_-$ drops to zero at the shaded boundary $\bar{\gamma}\to 1/\bar{\theta}=5$. \redEH{In Fig.~\ref{fig:NCQSL}(d), the open circles for $v_+(-\bar{\theta},-\bar{\gamma})$ fall on the curve of $v_-(\bar{\theta},\bar{\gamma})$, which confirms this inversion symmetry.} Finally, whereas the Fock--Darwin speeds at $\bar{\theta}=0$, $v_\pm/v_0=\sqrt{1+\bar{\gamma}^2/4}\pm\bar{\gamma}/2$, remain strictly positive at all finite fields, setting $\bar{\theta}=\bar{\gamma}$ yields $\Omega_{\mathrm{eff}}=1$ and $v_\pm/v_0=1\pm\bar{\theta}$. Along this balanced line (black dotted line in Fig.~\ref{fig:NCQSL}), the NC dot attains the minimum speed for a given $\omega_L$, because a Fock--Darwin dot with the same $\omega_0$ and $\omega_L$ has $\Omega_{\mathrm{eff}}=\sqrt{1+\omega_L^2}>1$ and therefore evolves faster.

\section{Chiral Selection beyond the Spectrum}
\label{sec:kick}

\redEH{Because the speed bounds in Sec.~\ref{sec:qsl_pure} depend only on the spectrum, they cannot distinguish the NC dot from an isospectral Fock--Darwin (FD) dot of the same mass $m^*$, whose spectrum is set by a magnetic field alone rather than by two independent non-commutative and magnetic parameters. Unlike nonlinear speed-ups~\cite{Deffner2022}, the dynamics here is strictly linear, and the speed limits hold without modification. The two dots differ instead in how an external force acting on the physical position couples to the two chiral modes. We first derive this chiral selection from the expansion of the physical position in the chiral modes. We then show its two consequences, the dipole absorption line strengths in linear response (Sec.~\ref{subsec:dipole}) and the time-estimation QFI after an impulsive kick applied to the ground state (Sec.~\ref{subsec:kick_qfi}).}

\begin{figure*}[t]
\centering
\includegraphics{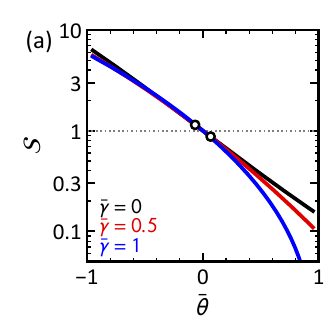}\hspace{2mm}%
\includegraphics{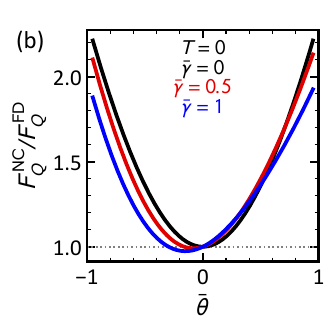}\hspace{2mm}%
\includegraphics{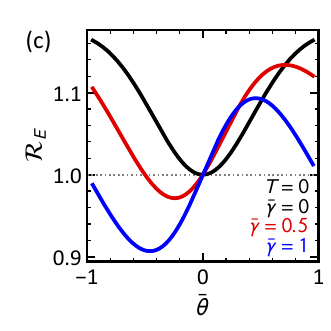}
\caption{Chiral selection in the NC dot compared with the spectrally identical Fock--Darwin (FD) dot. (a) Normalized dipole absorption line-strength ratio $\mathcal{S}$ of Eq.~\eqref{eq:line_ratio}, with circles marking graphene on hBN at $B=0$ in both valleys ($\bar{\theta}=\pm 0.067$). (b) Time-estimation QFI ratio $\mathcal{F}_Q^{\mathrm{NC}}/\mathcal{F}_Q^{\mathrm{FD}}$ at equal impulse $\mathcal{P}$ and zero temperature ($T=0$). (c) Ratio $\mathcal{R}_E$ of Eq.~\eqref{eq:RE} at equal deposited energy and $T=0$. Curves for $\bar{\gamma}=0$ (black), $0.5$ (red), and $1$ (blue) terminate at $\bar{\theta}\bar{\gamma}=0.98$ to stay within the allowed regime ($\bar{\theta}\bar{\gamma}<1$), while negative $\bar{\gamma}$ values follow from the inversion symmetry $(\bar{\theta},\bar{\gamma})\to(-\bar{\theta},-\bar{\gamma})$.}
\label{fig:kick_qfi}
\end{figure*}

The physical position is linear in the chiral ladder operators, $\hat{X}_{\mathrm{phys}}=\sum_{j=R,L}(c_j\hat{a}_j+c_j^*\hat{a}_j^\dagger)$, with $\hat{X}_{\mathrm{phys}}=\tilde{X}$ for the NC dot and the commuting coordinate $\hat{X}=\hat{x}/l_0$ (equal to $\hat{X}_0$ at $\bar{\theta}=0$) for the FD dot. From Eq.~\eqref{eq:bopp1} (Appendix~\ref{app:diag}),
\begin{equation}
\text{NC: } c_{R,L}=\frac{\kappa}{2\eta}\mp\frac{\bar{\theta}\,\eta}{4\kappa},\qquad
\text{FD: } c_R=c_L=\frac{1}{2\sqrt{\Omega_{\mathrm{eff}}}}.
\label{eq:kick_coeffs}
\end{equation}
The term $-(\bar{\theta}/2\kappa)\hat{P}_{y0}$ in $\tilde{X}$ makes $c_R\neq c_L$. A force on the position therefore couples unequally to the two chiral modes, which cannot occur in a commutative dot. The coefficients $c_{R,L}$ are fixed by physical operators and do not depend on the Bopp representation.

\subsection{Dipole absorption line strengths}
\label{subsec:dipole}

The chiral selection appears directly in dipole absorption. Because the electric dipole couples to $\tilde{X}$, transitions from the ground state $|0,0\rangle$ to $|1_R\rangle=|1,0\rangle$ and $|1_L\rangle=|0,1\rangle$ occur at $\omega_-$ and $\omega_+$ with rates proportional to $|\langle1_j|\tilde{X}|0,0\rangle|^2=|c_j|^2$ by Fermi's golden rule. Including the photon energy factor gives absorption line strengths $S_R\propto\omega_-|c_R|^2$ and $S_L\propto\omega_+|c_L|^2$, which is exact for a quadratic Hamiltonian with linear coupling to $\tilde{X}$. An isospectral commutative dot has $|c_R|=|c_L|$ and $S_R/S_L=\omega_-/\omega_+$. Normalizing by this ratio gives
\begin{equation}
\mathcal{S}\equiv\frac{S_R/S_L}{\omega_-/\omega_+}=\left|\frac{c_R}{c_L}\right|^2=\left(\frac{2\kappa^2-\bar{\theta}\eta^2}{2\kappa^2+\bar{\theta}\eta^2}\right)^2\simeq1-2\bar{\theta},
\label{eq:line_ratio}
\end{equation}
where the last approximation holds for small $\bar{\theta}$ and weak field. Because $\mathcal{S}$ depends only on the strengths and frequencies of the two lines in a single spectrum, it requires no commutative reference sample. Any deviation $\mathcal{S}\neq1$ is a first-order signature of non-commutativity at fixed spectrum [Fig.~\ref{fig:kick_qfi}(a)]. The result extends to $N_e$ interacting electrons in the same valley when interactions depend only on relative physical coordinates: the scaled center-of-mass operators $\sum_{n=1}^{N_e}\tilde{R}_{i,n}/\sqrt{N_e}$ and $\sum_{n=1}^{N_e}\tilde{P}_{i,n}/\sqrt{N_e}$, where $n$ labels the electrons, satisfy Eq.~\eqref{eq:nc_dimless} and commute with all relative variables. The generalized Kohn theorem~\cite{Maksym1990,Peeters1990} therefore holds, the dipole couples only to the center of mass, and Eq.~\eqref{eq:line_ratio} remains exact.

Unlike the side jump and the linear term in $\mathcal{R}_E$ below, $\mathcal{S}$ does not require valley polarization. At $B=0$, the two valleys produce lines at identical frequencies with exchanged chirality labels. In both valleys, the lower line is therefore weaker by the same factor $\simeq1-2|\bar{\theta}|$ than in a commutative dot. \redEH{The ratio $\mathcal{S}$ is therefore even in the valley index and measures the magnitude of $\bar{\theta}$ rather than the valley occupation.} At finite field, time-reversal symmetry breaking lifts the valley degeneracy, yielding four distinct lines, each with its own $\mathcal{S}$. In graphene on hBN ($|\bar{\theta}|\approx0.067$) the lower line is weakened by about $12\%$, compared with $\approx0.25\%$ in MoS$_2$.

\redEH{This differs from conventional valleytronics in TMDs, in which circularly polarized light addresses the $\pm K$ valleys through ``interband'' transitions across the band gap. Their photon energy is set by the gap, about $1.6$--$2$~eV, which lies in the visible to near-infrared range~\cite{Yao2008,Xiao2012TMD}. The lines considered here are ``intraband'' transitions between confined levels of the conduction band. Their energy $\hbar\omega_0\omega_\pm$ is of order $\hbar\omega_0$, a few meV, which lies in the far-infrared (terahertz) range. Circularly polarized light at these frequencies would also distinguish the valleys, because it selects the lower line in one valley and the upper line in the other. Like every observable odd in $\bar{\theta}$, this contrast requires valley polarization.}

\subsection{Time-estimation QFI after an impulsive kick}
\label{subsec:kick_amplitudes}
\label{subsec:kick_qfi}

Starting from the ground state, we apply $F_x(t)=\mathcal{P}\,\delta(t)$ through the potential $-F_x(t)\hat{X}_{\mathrm{phys}}$. The unitary kick $\hat{U}=\exp(i\mathcal{P}\hat{X}_{\mathrm{phys}})$ shifts $\tilde{P}_x$ by $\mathcal{P}$ and prepares a two-mode chiral coherent state $|\alpha_R,\alpha_L\rangle$ with unequal amplitudes $|\alpha_j|=\mathcal{P}|c_j|$, whose centroid follows Eq.~\eqref{eq:chiral_circulation}. After the pulse, $\langle\tilde{X}(\tau)\rangle$ oscillates at $\omega_-$ and $\omega_+$ with amplitudes $2\mathcal{P}|c_R|^2$ and $2\mathcal{P}|c_L|^2$, the time-domain counterpart of the two absorption lines. The pulse also induces the side jump $\bar{\theta}\mathcal{P}$ of Eq.~\eqref{eq:side_jump_kin}, and the deposited energies are
\begin{equation}
E_{\mathrm{dep}}^{\mathrm{NC}}=\tfrac{1}{2}\hbar\omega_0\mathcal{P}^2(1+\bar{\theta}^2),\qquad E_{\mathrm{dep}}^{\mathrm{FD}}=\tfrac{1}{2}\hbar\omega_0\mathcal{P}^2 .
\label{eq:kick_energy}
\end{equation}

For a displaced thermal state with chiral occupations $\bar{n}_j$, the Gaussian-state time-estimation QFI is~\cite{Pinel2013,Monras2013,Safranek2015}
\begin{equation}
\mathcal{F}_Q=4\omega_0^2\left[\frac{\omega_-^2|\alpha_R|^2}{2\bar{n}_R+1}+\frac{\omega_+^2|\alpha_L|^2}{2\bar{n}_L+1}\right],
\label{eq:kick_FQ}
\end{equation}
which reduces to $4(\Delta E)^2/\hbar^2$ at $T=0$. Since both $\mathcal{F}_Q$ and $E_{\mathrm{dep}}$ scale as $\mathcal{P}^2$, comparing the two dots at equal deposited energy defines
\begin{equation}
\mathcal{R}_E=\frac{(\mathcal{F}_Q/E_{\mathrm{dep}})_{\mathrm{NC}}}{(\mathcal{F}_Q/E_{\mathrm{dep}})_{\mathrm{FD}}},
\label{eq:RE}
\end{equation}
where $\mathcal{F}_Q/E_{\mathrm{dep}}$ is proportional to the energy-weighted mean frequency of the excitation; $\mathcal{R}_E>1$ indicates that non-commutativity steers weight into the faster chiral mode.

At equal impulse [Fig.~\ref{fig:kick_qfi}(b)], the NC dot reaches up to $\approx2.2$ times the QFI of the FD dot, largely due to the extra energy $(1+\bar{\theta}^2)$ stored by the side jump. At $k_BT=\hbar\omega_0$, Eq.~\eqref{eq:kick_FQ} alters this ratio by at most $7\%$. At equal deposited energy [Fig.~\ref{fig:kick_qfi}(c)], a genuine non-commutative shift remains. For $\bar{\gamma}=0$ it is always a gain, rising to $\approx16\%$ as $|\bar{\theta}|\to1$. For same-sign $\bar{\theta}$ and $\bar{\gamma}$ the gain reaches $\approx13\%$, whereas opposite signs steer weight into the slower mode and lower $\mathcal{R}_E$ to $\approx0.91$. On the compensation line, $\mathcal{R}_E=1$. For small $|\bar{\theta}|$, $\mathcal{R}_E\simeq1+\bar{\theta}\bar{\gamma}/(2+\bar{\gamma}^2)$, deviating from unity by at most $0.35|\bar{\theta}|$ and reducing to $1+\bar{\theta}^2/2$ at $\bar{\gamma}=0$. Across all $\bar{\gamma}$, the shift is at most $\approx3\times10^{-4}$ in TMD dots and $2\%$ in graphene on hBN, much smaller than $1-\mathcal{S}$. By Eq.~\eqref{eq:kick_FQ}, $\mathcal{R}_E$ is determined entirely by $\mathcal{S}$ and $\omega_\pm$ and is therefore accessible from the same line strengths or oscillation amplitudes. These results assume an instantaneous impulse coupled to $\tilde{X}$ and the minimal algebra.

\section{Conclusion}
\label{sec:conclusion}

We have analyzed quantum speed limits, dipole absorption, and post-kick time-estimation metrology in a two-dimensional non-commutative harmonic quantum dot within the physical regime $\bar{\theta}\bar{\gamma}<1$. For pure chiral superpositions, the Berry curvature $\bar{\theta}$ and external magnetic field $\bar{\gamma}$ act as independent controls over the evolution speeds: the splitting $(v_+-v_-)/v_0=\bar{\theta}+\bar{\gamma}$ depends solely on their sum, whereas the product $v_+v_-/v_0^2=1-\bar{\theta}\bar{\gamma}$ depends solely on their product, driving the right-chiral speed $v_-$ to zero as $\bar{\theta}\bar{\gamma}\to 1^-$. Because this spectrum is identical to that of an isospectral Fock--Darwin dot or a rotating isotropic harmonic trap---the latter offering an experimental route in rotating quantum gases to the strong-coupling regime $\bar{\theta}\bar{\gamma}\sim 1$---spectrum-based speed bounds alone cannot distinguish non-commutativity from magnetic fields or mechanical rotation.

A direct dynamical distinction emerges when an external field or force couples to the physical position $\tilde{X}$. Independent of the Bopp representation, the non-commutative structure produces unequal couplings to the two chiral modes ($c_R\neq c_L$). In linear dipole absorption, this yields a self-calibrated line-strength ratio $\mathcal{S}\simeq 1-2\bar{\theta}$ that requires no commutative reference sample, remains exact for interacting electrons in the same valley by the generalized Kohn theorem, and requires no valley polarization at zero magnetic field. For graphene on hBN ($|\bar{\theta}|\approx 0.067$), the lower absorption line weakens by about $12\%$, compared with $\approx 0.25\%$ in $\mathrm{MoS}_2$. In the time domain, an impulsive force pulse of strength $\mathcal{P}$ induces a transverse side jump $\bar{\theta}\mathcal{P}$, deposits extra energy by a factor $(1+\bar{\theta}^2)$, and produces an equal-energy QFI ratio $\mathcal{R}_E$ determined entirely by $\mathcal{S}$ and $\omega_\pm$. While $\mathcal{R}_E$ reaches up to a $16\%$ enhancement as $|\bar{\theta}|\to 1$ at $\bar{\gamma}=0$, its shift in solid-state realizations (at most $\approx 2\%$ in graphene on hBN and $\approx 3\times 10^{-4}$ in TMD dots) is substantially smaller than the first-order spectroscopic signature $1-\mathcal{S}$.

Our analysis assumes the minimal non-commutative algebra with constant Berry curvature near the band edge, ideal harmonic confinement, and pulse durations much shorter than the chiral oscillation periods ($\tau_{\mathrm{pulse}}\ll\omega_\pm^{-1}$). Extending this framework to open-system decoherence, anharmonic confinement potentials, or non-Gaussian probe states would clarify how chiral selection and metrological sensitivity behave under realistic experimental dissipation.

\begin{acknowledgments}
The authors acknowledge the use of large language models (Gemini and Claude) to assist with language polishing and the verification of intermediate mathematical derivations. All physical interpretations, analytical results, and numerical calculations were independently verified by the authors, who take full responsibility for the content of the manuscript.
\end{acknowledgments}


\bibliography{PaperA_refs}

\onecolumngrid
\appendix

\section{Non-commutative phase-space commutators}
\label{app:nc_comm}

To obtain Eq.~\eqref{eq:intro_nc}, we start from the Peierls-substituted kinematic momentum $\tilde{p}_i = \hat{p}_i - eA_i(\hat{\mathbf{r}})$ with $[\hat{r}_i, \hat{p}_j] = i\hbar\delta_{ij}$, i.e.,
\begin{equation}
    \begin{aligned}
        [\tilde{p}_x,\tilde{p}_y] &= [\hat{p}_x-eA_x,\hat{p}_y-eA_y]\\
        &= [\hat{p}_x, \hat{p}_y]-e[\hat{p}_x,A_y]-e[A_x,\hat{p}_y]+e^2[A_x,A_y]\\
        &= i \hbar e \left( \frac{\partial A_y}{\partial x} -\frac{\partial A_x}{\partial y} \right) = i \hbar e B.
    \end{aligned}
    \label{eq:appA_p}
\end{equation}
For the intraband-projected position $\tilde{r}_i = \hat{r}_i + \mathcal{A}_i(\hat{\mathbf{k}})$ in crystal-momentum representation $\hat{r}_i = i\partial_{k_i}$ ($[\hat{r}_i, \hat{k}_j] = i\delta_{ij}$),
\begin{equation}
    \begin{aligned}
        [\tilde{x},\tilde{y}] &= [\hat{x}+\mathcal{A}_x(\hat{\mathbf{k}}), \hat{y}+\mathcal{A}_y(\hat{\mathbf{k}})]\\
        &= [\hat{x},\mathcal{A}_y(\hat{\mathbf{k}})] + [\mathcal{A}_x(\hat{\mathbf{k}}),\hat{y}]\\
        &= i\left(\frac{\partial\mathcal{A}_y}{\partial k_x} - \frac{\partial\mathcal{A}_x}{\partial k_y}\right) = i\bar{\Omega},
    \end{aligned}
    \label{eq:appA_x}
\end{equation}
where $\epsilon_{ij}\partial_{k_i}\mathcal{A}_j = \bar{\Omega}$ across the wavepacket support~\cite{Xiao2010Berry,Duval2006}. Evaluating $[\tilde{r}_i,\tilde{p}_j]$ directly from $\tilde{r}_i = \hat{r}_i + \mathcal{A}_i(\hat{\mathbf{k}})$ and $\tilde{p}_j = \hat{p}_j - eA_j(\hat{\mathbf{r}})$ (with $\hat{\mathbf{k}}=\hat{\mathbf{p}}/\hbar$) produces an $\mathcal{O}(\bar{\Omega}eB/\hbar)=\mathcal{O}(\bar{\theta}\bar{\gamma})$ cross term. We therefore adopt Eq.~\eqref{eq:intro_nc}, including $[\tilde{r}_i,\tilde{p}_j]=i\hbar\delta_{ij}$, as the defining algebra of the model. The scaling factor $\kappa$ in Appendix~\ref{app:kappa} does not eliminate this cross term; it ensures that the Bopp-shifted operators satisfy the adopted algebra exactly. Resolving the same cross term via the DH brackets~\cite{Duval2000,Duval2006} multiplies Eq.~\eqref{eq:intro_nc} by $(1-\bar{\theta}\bar{\gamma})^{-1}$.

Because the DH brackets equal Eq.~\eqref{eq:intro_nc} with $\hbar\to\hbar/D$, where $D=1-\bar{\theta}\bar{\gamma}$, and the Hamiltonian is quadratic, every eigenvalue is divided by $D$. Using $\omega_+\omega_-=D$, the DH spectrum reads
\begin{equation}
E^{\mathrm{DH}}_{N_R,N_L}=\frac{E_{N_R,N_L}}{D}=\hbar\omega_0\left[\frac{N_R}{\omega_+}+\frac{N_L}{\omega_-}+\frac{\Omega_{\mathrm{eff}}}{D}\right],
\label{eq:appA_DH}
\end{equation}
with $E_{N_R,N_L}$ from Eq.~\eqref{eq:energy}. To leading order in $\bar{\theta}\bar{\gamma}$ both spectra agree, whereas near $\bar{\theta}\bar{\gamma}\to1^-$ the right-chiral gap $\hbar\omega_0/\omega_+\to\hbar\omega_0/(2\Omega_{\mathrm{eff}})$ remains finite while the left-chiral gap $\hbar\omega_0/\omega_-$ diverges. The flat band of Sec.~\ref{subsec:spectrum} is thus specific to the minimal algebra. Equation~\eqref{eq:appA_DH} remains a Fock--Darwin spectrum with confinement frequency $\omega_0/\sqrt{D}$ and cyclotron frequency $\omega_0(\bar{\theta}+\bar{\gamma})/D$.

\section{Foldy Wouthuysen Transformation}
\label{app:fw}

In this appendix we derive the single-band description of Sec.~\ref{sec:model_dyn} from the massive Dirac Hamiltonian of a gate-defined dot by an explicit Foldy--Wouthuysen (FW) transformation~\cite{Foldy1950}, and we identify the terms that the NC oscillator does and does not contain.

\subsection{Hamiltonian and power counting}

In valley $\xi=\pm1$, the dot is described by
\begin{equation}
\hat{H}=\sigma_z\Delta+\hat{\mathcal{O}}+V(\hat{\mathbf{r}}),\qquad \hat{\mathcal{O}}=v_F\,(\xi\sigma_x\tilde{p}_x+\sigma_y\tilde{p}_y),\qquad V=\tfrac12 m^*\omega_0^2\hat{r}^2,
\label{eq:appFW_H}
\end{equation}
with the kinematic momentum $\tilde{\mathbf{p}}=\hat{\mathbf{p}}-e\mathbf{A}(\hat{\mathbf{r}})$ of Sec.~\ref{subsec:bopp}, the half gap $\Delta=E_{\mathrm{gap}}/2$, and the band-edge mass $m^*=\Delta/v_F^2$. The mass term $\sigma_z\Delta$ and the potential $V$ are even, i.e., they commute with $\sigma_z$, whereas $\hat{\mathcal{O}}$ is odd, $\sigma_z\hat{\mathcal{O}}=-\hat{\mathcal{O}}\sigma_z$, and couples the conduction and valence bands. It is convenient to write $\hat{\mathcal{O}}=v_F\,\Sigma_i\tilde{p}_i$ with $\boldsymbol{\Sigma}=(\xi\sigma_x,\sigma_y)$, which obeys
\begin{equation}
\Sigma_i\Sigma_j=\delta_{ij}+i\xi\epsilon_{ij}\sigma_z,
\label{eq:appFW_sigma}
\end{equation}
where $\epsilon_{xy}=-\epsilon_{yx}=1$. The expansion parameter is $\varepsilon=\hbar\omega_0/\Delta=2|\bar{\theta}|$. For states near the band edge $V\sim\hbar\omega_0=\varepsilon\Delta$ and $\tilde{p}^2/m^*\sim\hbar\omega_0$, which gives $\hat{\mathcal{O}}\sim\varepsilon^{1/2}\Delta$. A magnetic field with $\hbar\omega_c\lesssim\hbar\omega_0$ does not change this counting. We keep all even terms up to order $\varepsilon^2\Delta=(\hbar\omega_0)^2/\Delta$.

\subsection{The transformation}

We define the unitary transformation
\begin{equation}
\hat{U}=e^{i\hat{S}},\qquad \hat{S}=-\frac{i\sigma_z\hat{\mathcal{O}}}{2\Delta},
\label{eq:appFW_S}
\end{equation}
where $\hat{S}$ is Hermitian because $(\sigma_z\hat{\mathcal{O}})^\dagger=\hat{\mathcal{O}}\sigma_z=-\sigma_z\hat{\mathcal{O}}$. The transformed Hamiltonian follows from the Baker--Campbell--Hausdorff series,
\begin{equation}
\hat{H}'=\hat{U}\hat{H}\hat{U}^\dagger=\hat{H}+i[\hat{S},\hat{H}]+\frac{i^2}{2!}[\hat{S},[\hat{S},\hat{H}]]+\frac{i^3}{3!}[\hat{S},[\hat{S},[\hat{S},\hat{H}]]]+\dots
\label{eq:appFW_BCH}
\end{equation}
The generator is chosen to remove the leading odd term. Using $\sigma_z^2=1$ and $\sigma_z\hat{\mathcal{O}}\sigma_z=-\hat{\mathcal{O}}$,
\begin{equation}
i[\hat{S},\sigma_z\Delta]=\frac{1}{2}\big(\sigma_z\hat{\mathcal{O}}\sigma_z-\hat{\mathcal{O}}\big)=-\hat{\mathcal{O}},
\label{eq:appFW_cancel}
\end{equation}
which cancels $\hat{\mathcal{O}}$ in $\hat{H}$. Evaluating the remaining commutators in Eq.~\eqref{eq:appFW_BCH} with the same two rules and collecting terms up to order $\varepsilon^2\Delta$ gives the standard result~\cite{Foldy1950,BjorkenDrell1964}
\begin{equation}
\hat{H}'=\sigma_z\left(\Delta+\frac{\hat{\mathcal{O}}^2}{2\Delta}-\frac{\hat{\mathcal{O}}^4}{8\Delta^3}\right)+V-\frac{1}{8\Delta^2}\big[\hat{\mathcal{O}},[\hat{\mathcal{O}},V]\big]+\hat{\mathcal{O}}',\qquad \hat{\mathcal{O}}'=\frac{\sigma_z}{2\Delta}[\hat{\mathcal{O}},V]-\frac{\hat{\mathcal{O}}^3}{3\Delta^2}.
\label{eq:appFW_Hprime}
\end{equation}
The remaining odd part is of order $\hat{\mathcal{O}}'\sim\varepsilon^{3/2}\Delta$. A second transformation with $\hat{S}'=-i\sigma_z\hat{\mathcal{O}}'/(2\Delta)$ removes it and generates even terms of order $\hat{\mathcal{O}}'^2/\Delta\sim\varepsilon^3\Delta$, beyond the order kept. The Hamiltonian is then block diagonal, and the conduction band is its $\sigma_z=+1$ block,
\begin{equation}
\hat{H}_{\rm eff}=\Delta+\frac{\hat{\mathcal{O}}^2}{2\Delta}-\frac{\hat{\mathcal{O}}^4}{8\Delta^3}+V-\frac{1}{8\Delta^2}\big[\hat{\mathcal{O}},[\hat{\mathcal{O}},V]\big]\Big|_{\sigma_z=+1}+\mathcal{O}\!\left(\frac{(\hbar\omega_0)^3}{\Delta^2}\right).
\label{eq:appFW_Heff}
\end{equation}

\subsection{Evaluation of the terms}

With Eq.~\eqref{eq:appFW_sigma} and $[\tilde{p}_x,\tilde{p}_y]=i\hbar eB$,
\begin{equation}
\hat{\mathcal{O}}^2=v_F^2\,\Sigma_i\Sigma_j\tilde{p}_i\tilde{p}_j=v_F^2\big(\tilde{p}^2+i\xi\sigma_z[\tilde{p}_x,\tilde{p}_y]\big)=v_F^2\big(\tilde{p}^2-\xi\hbar eB\,\sigma_z\big).
\label{eq:appFW_O2}
\end{equation}
The first term gives the kinetic energy $\tilde{p}^2/(2m^*)$, and the second gives the orbital magnetic moment of the band edge, $-\xi\hbar eB/(2m^*)=-\xi\hbar\omega_0\bar{\gamma}/2$ at $\sigma_z=+1$, i.e., the valley Zeeman shift~\cite{Xiao2007Valley}. The quartic term is $-\hat{\mathcal{O}}^4/(8\Delta^3)=-(\tilde{p}^2-\xi\hbar eB)^2/(8m^{*3}v_F^2)$ at $\sigma_z=+1$. For the double commutator, $[\tilde{p}_i,V]=-i\hbar\,\partial_iV$ gives $[\hat{\mathcal{O}},V]=-i\hbar v_F\,\Sigma_j\partial_jV$, and Eq.~\eqref{eq:appFW_sigma} then gives
\begin{equation}
\big[\hat{\mathcal{O}},[\hat{\mathcal{O}},V]\big]=-\hbar^2v_F^2\,\nabla^2V-2\xi\hbar v_F^2\,\sigma_z\big(\partial_xV\,\tilde{p}_y-\partial_yV\,\tilde{p}_x\big),
\label{eq:appFW_DC}
\end{equation}
where we used $\partial_x\partial_yV=\partial_y\partial_xV$. For the parabolic potential, $\nabla^2V=2m^*\omega_0^2$ and $\partial_xV\,\tilde{p}_y-\partial_yV\,\tilde{p}_x=m^*\omega_0^2\hat{L}$, with the kinetic angular momentum $\hat{L}=\hat{x}\tilde{p}_y-\hat{y}\tilde{p}_x$, which equals $\hbar\hat{L}_z$ at $B=0$. Collecting all terms,
\begin{equation}
\hat{H}_{\rm eff}=\Delta+\frac{(\hbar\omega_0)^2}{4\Delta}+\frac{\tilde{p}^2}{2m^*}+V-\frac{\xi\hbar eB}{2m^*}+\frac{\xi(\hbar\omega_0)^2}{4\Delta}\frac{\hat{L}}{\hbar}-\frac{(\tilde{p}^2-\xi\hbar eB)^2}{8m^{*3}v_F^2}.
\label{eq:appFW_final}
\end{equation}
The second term is the constant Darwin shift, the fifth is the valley Zeeman shift, the sixth is the pseudospin--orbit coupling, and the last is the non-parabolicity of the band.

\subsection{Projected position and Berry curvature}

The same transformation acts on the position operator, $\hat{\mathbf{r}}'=\hat{U}\hat{\mathbf{r}}\hat{U}^\dagger=\hat{\mathbf{r}}+i[\hat{S},\hat{\mathbf{r}}]-\frac{1}{2}[\hat{S},[\hat{S},\hat{\mathbf{r}}]]+\dots$. The first-order term $i[\hat{S},\hat{r}_i]=-i\hbar v_F\sigma_z\Sigma_i/(2\Delta)$ is odd and describes interband Zitterbewegung, which the block diagonalization removes. The second-order term is even. Using Eq.~\eqref{eq:appFW_sigma} and setting $\sigma_z=+1$ gives the position operator of the conduction band,
\begin{equation}
\tilde{x}=\hat{x}+\frac{\xi\hbar v_F^2}{4\Delta^2}\tilde{p}_y,\qquad \tilde{y}=\hat{y}-\frac{\xi\hbar v_F^2}{4\Delta^2}\tilde{p}_x,
\label{eq:appFW_position}
\end{equation}
whose shift is the Berry connection of the band in this gauge. Its components no longer commute,
\begin{equation}
[\tilde{x},\tilde{y}]=-\frac{\xi\hbar v_F^2}{4\Delta^2}\big([\hat{x},\tilde{p}_x]+[\hat{y},\tilde{p}_y]\big)=i\bar{\Omega},\qquad \bar{\Omega}=-\frac{\xi\hbar^2v_F^2}{2\Delta^2},
\label{eq:appFW_curvature}
\end{equation}
up to a correction of order $\bar{\Omega}^2eB/\hbar$, which is the $\mathcal{O}(\bar{\theta}\bar{\gamma})$ cross term discussed in Appendix~\ref{app:nc_comm}. This is the band-edge Berry curvature of the massive Dirac model~\cite{Xiao2007Valley}, and with $\bar{\theta}=\bar{\Omega}/l_0^2=\bar{\Omega}m^*\omega_0/\hbar$ it gives $\bar{\theta}=-\xi\hbar\omega_0/(2\Delta)$.

\subsection{Non-commutative oscillator}

We now express $\hat{H}_{\rm eff}$ in the projected position. With $a=\xi\hbar v_F^2/(4\Delta^2)$, Eq.~\eqref{eq:appFW_position} reads $\tilde{x}=\hat{x}+a\tilde{p}_y$ and $\tilde{y}=\hat{y}-a\tilde{p}_x$. Because $[\hat{x},\tilde{p}_y]=[\hat{y},\tilde{p}_x]=0$ in the symmetric gauge,
\begin{equation}
\tilde{x}^2+\tilde{y}^2=\hat{x}^2+\hat{y}^2+2a\hat{L}+a^2\tilde{p}^2 .
\end{equation}
Multiplying by $\frac12m^*\omega_0^2$ and using $m^*v_F^2=\Delta$,
\begin{equation}
\frac12m^*\omega_0^2\big(\tilde{x}^2+\tilde{y}^2\big)=V+\frac{\xi(\hbar\omega_0)^2}{4\Delta}\frac{\hat{L}}{\hbar}+\frac12m^*\omega_0^2a^2\tilde{p}^2 .
\label{eq:appFW_Vproj}
\end{equation}
The second term is exactly the pseudospin--orbit term of Eq.~\eqref{eq:appFW_final}, and the last term is of order $\varepsilon^3\Delta$. The pseudospin--orbit coupling is therefore the confining potential evaluated at the projected position, and Eq.~\eqref{eq:appFW_final} becomes
\begin{equation}
\hat{H}_{\rm eff}=\frac{\tilde{p}_x^2+\tilde{p}_y^2}{2m^*}+\frac{m^*\omega_0^2\big(\tilde{x}^2+\tilde{y}^2\big)}{2}+\Delta+\frac{(\hbar\omega_0)^2}{4\Delta}-\frac{\xi\hbar eB}{2m^*}-\frac{(\tilde{p}^2-\xi\hbar eB)^2}{8m^{*3}v_F^2}+\mathcal{O}(\varepsilon^3\Delta).
\label{eq:appFW_NC}
\end{equation}
The first two terms are the NC oscillator of Eq.~\eqref{eq:ham_nc}. Its operators obey
\begin{equation}
[\tilde{x},\tilde{y}]=i\bar{\Omega}\Big(1+\frac{\bar{\theta}\bar{\gamma}}{4}\Big),\qquad [\tilde{p}_x,\tilde{p}_y]=i\hbar eB,\qquad [\tilde{r}_i,\tilde{p}_j]=i\hbar\delta_{ij}\Big(1+\frac{\bar{\theta}\bar{\gamma}}{2}\Big),
\label{eq:appFW_algebra}
\end{equation}
which is the algebra of Eq.~\eqref{eq:intro_nc} up to the $\mathcal{O}(\bar{\theta}\bar{\gamma})$ corrections of Appendix~\ref{app:nc_comm}. At $B=0$ these corrections vanish, and Eq.~\eqref{eq:intro_nc} holds exactly at this order.

The remaining terms in Eq.~\eqref{eq:appFW_NC} change the spectrum of Eq.~\eqref{eq:energy} in three ways. The Darwin term shifts every level by $(\hbar\omega_0)^2/(4\Delta)$. The valley Zeeman term is independent of the state at this order and shifts every level of valley $\xi$ by the same amount,
\begin{equation}
E^{(\xi)}_{N_R,N_L}=E_{N_R,N_L}-\xi\frac{\hbar\omega_0\bar{\gamma}}{2},
\label{eq:appFW_Zeeman}
\end{equation}
where $E_{N_R,N_L}$ is evaluated with the curvature $\bar{\theta}$ of valley $\xi$. It splits the two valleys by $\hbar\omega_0|\bar{\gamma}|=\hbar\omega_c$ and can select a single-valley ground state, but it leaves the level spacings $\hbar\omega_0\omega_\pm$ unchanged. The transition frequencies, the quantum speed limits, and the QFI depend only on these spacings and are therefore unaffected. The non-parabolic term, which at $B=0$ (where $\tilde{\mathbf{p}}=\hat{\mathbf{p}}$) reads $-\hat{p}^4/(8m^{*3}v_F^2)$, is of the same order $\varepsilon^2\Delta$ as the pseudospin--orbit term and has no counterpart in the constant-commutator algebra. Unlike the other two terms, it changes the spacings. In first-order perturbation theory it lowers the ground state by $(\hbar\omega_0)^2/(4\Delta)$ and both states $|1,0\rangle$ and $|0,1\rangle$ by $3(\hbar\omega_0)^2/(4\Delta)$, because it is invariant under rotations and reflections. Both chiral frequencies therefore decrease by the same amount, $(\hbar\omega_0)^2/(2\Delta)=\hbar\omega_0|\bar{\theta}|$. Their splitting, and with it every chirality-odd quantity such as $\Delta v$ and $\mathcal{S}$, is unchanged at this order, whereas the mean speed $(v_++v_-)/2$ is lowered by $v_0|\bar{\theta}|$. In the NC oscillator at $B=0$, the term $-\omega_L\hbar\omega_0\hat{L}_z$ of Eq.~\eqref{eq:h_canonical}, with $\omega_L=\bar{\theta}/2=-\xi\hbar\omega_0/(4\Delta)$, reproduces the pseudospin--orbit coupling in magnitude and sign, and both give the zero-field chiral splitting $\hbar\omega_0|\bar{\theta}|=(\hbar\omega_0)^2/(2\Delta)$. At $B=0$ the NC oscillator therefore contains every chirality-odd term of the Dirac dot to order $(\hbar\omega_0)^2/\Delta$.

\section{Bopp-shift scaling factor $\kappa$}
\label{app:kappa}

We map the dimensionless algebra
\begin{equation}
[\tilde{X},\tilde{Y}]=i\bar{\theta}, \qquad [\tilde{P}_{x},\tilde{P}_{y}]=i\bar{\gamma}, \qquad [\tilde{R}_{i},\tilde{P}_{j}]=i\delta_{ij},
\label{eq:appC_algebra}
\end{equation}
onto canonical operators $(\hat{X}_{0},\hat{Y}_{0},\hat{P}_{x0},\hat{P}_{y0})$ obeying $[\hat{X}_{0},\hat{P}_{x0}]=[\hat{Y}_{0},\hat{P}_{y0}]=i$ via
\begin{equation}
\begin{aligned}
\tilde{X} &= \kappa\hat{X}_{0}-\frac{\bar{\theta}}{2\kappa}\hat{P}_{y0}, \qquad & \tilde{Y} &= \kappa\hat{Y}_{0}+\frac{\bar{\theta}}{2\kappa}\hat{P}_{x0}, \\
\tilde{P}_{x} &= \kappa\hat{P}_{x0}+\frac{\bar{\gamma}}{2\kappa}\hat{Y}_{0}, \qquad & \tilde{P}_{y} &= \kappa\hat{P}_{y0}-\frac{\bar{\gamma}}{2\kappa}\hat{X}_{0}.
\end{aligned}
\label{eq:appC_bopp}
\end{equation}
Evaluating $[\tilde{X},\tilde{P}_{x}]$ gives
\begin{equation}
\begin{aligned}
[\tilde{X},\tilde{P}_{x}] &= \left[\kappa\hat{X}_{0}-\frac{\bar{\theta}}{2\kappa}\hat{P}_{y0},\, \kappa\hat{P}_{x0}+\frac{\bar{\gamma}}{2\kappa}\hat{Y}_{0}\right] \\
&= \kappa^{2}[\hat{X}_{0},\hat{P}_{x0}]-\frac{\bar{\theta}\bar{\gamma}}{4\kappa^{2}}[\hat{P}_{y0},\hat{Y}_{0}] = i\left(\kappa^{2}+\frac{\bar{\theta}\bar{\gamma}}{4\kappa^{2}}\right).
\end{aligned}
\label{eq:appC_comm_res}
\end{equation}
Requiring $[\tilde{X},\tilde{P}_{x}]=i$ yields $4\kappa^{4}-4\kappa^{2}+\bar{\theta}\bar{\gamma}=0$, with roots
\begin{equation}
\kappa^{2} = \frac{1\pm\sqrt{1-\bar{\theta}\bar{\gamma}}}{2}.
\label{eq:appC_k2}
\end{equation}
The positive branch is the one with $\kappa\to 1$ as $\bar{\theta}\bar{\gamma}\to 0$, and choosing it gives
\begin{equation}
\kappa = \sqrt{\frac{1+\sqrt{1-\bar{\theta}\bar{\gamma}}}{2}}, \qquad (\bar{\theta}\bar{\gamma} < 1).
\label{eq:appC_k}
\end{equation}
Direct substitution verifies the remaining brackets:
\begin{enumerate}[leftmargin=1.8em, itemsep=2pt, topsep=2pt]
\item $[\tilde{Y},\tilde{P}_{y}] = i\left(\kappa^{2}+\frac{\bar{\theta}\bar{\gamma}}{4\kappa^{2}}\right) = i$.
\item $[\tilde{X},\tilde{Y}] = \frac{\bar{\theta}}{2}(i)-\frac{\bar{\theta}}{2}(-i) = i\bar{\theta}$.
\item $[\tilde{P}_{x},\tilde{P}_{y}] = -\frac{\bar{\gamma}}{2}(-i)+\frac{\bar{\gamma}}{2}(i) = i\bar{\gamma}$.
\item $[\tilde{X},\tilde{P}_{y}] = 0$ and $[\tilde{Y},\tilde{P}_{x}] = 0$.
\end{enumerate}

\section{Bopp-shifted Hamiltonian and chiral diagonalization}
\label{app:diag}

\subsection{Canonical form}

Substituting Eqs.~\eqref{eq:bopp1} and \eqref{eq:bopp2} into $\hat{h} = \frac{1}{2}(\tilde{P}_{x}^{2} + \tilde{P}_{y}^{2} + \tilde{X}^{2} + \tilde{Y}^{2})$ yields
\begin{equation}
\begin{aligned}
\tilde{X}^{2} &= \kappa^{2}\hat{X}_{0}^{2} - \bar{\theta}\hat{X}_{0}\hat{P}_{y0} + \frac{\bar{\theta}^{2}}{4\kappa^{2}}\hat{P}_{y0}^{2}, \\
\tilde{P}_{x}^{2} &= \kappa^{2}\hat{P}_{x0}^{2} + \bar{\gamma}\hat{P}_{x0}\hat{Y}_{0} + \frac{\bar{\gamma}^{2}}{4\kappa^{2}}\hat{Y}_{0}^{2}, \\
\tilde{Y}^{2} &= \kappa^{2}\hat{Y}_{0}^{2} + \bar{\theta}\hat{Y}_{0}\hat{P}_{x0} + \frac{\bar{\theta}^{2}}{4\kappa^{2}}\hat{P}_{x0}^{2}, \\
\tilde{P}_{y}^{2} &= \kappa^{2}\hat{P}_{y0}^{2} - \bar{\gamma}\hat{P}_{y0}\hat{X}_{0} + \frac{\bar{\gamma}^{2}}{4\kappa^{2}}\hat{X}_{0}^{2},
\end{aligned}
\label{eq:appD_squares}
\end{equation}
where we used $[\hat{X}_{0}, \hat{P}_{y0}] = [\hat{Y}_{0}, \hat{P}_{x0}] = 0$. Collecting the quadratic and cross terms with $\mu = \kappa^{2} + \bar{\theta}^{2}/(4\kappa^{2})$, $\nu = \kappa^{2} + \bar{\gamma}^{2}/(4\kappa^{2})$, and $\hat{L}_{z}=\hat{X}_{0}\hat{P}_{y0}-\hat{Y}_{0}\hat{P}_{x0}$ gives Eq.~\eqref{eq:h_canonical}:
\begin{equation}
\hat{h} = \frac{\mu}{2}\hat{P}_{0}^{2} + \frac{\nu}{2}\hat{R}_{0}^{2} - \frac{\bar{\theta} + \bar{\gamma}}{2}\hat{L}_{z} = \frac{\mu}{2}\hat{P}_{0}^{2} + \frac{\nu}{2}\hat{R}_{0}^{2} - \omega_{L}\hat{L}_{z}.
\label{eq:appD_hcan}
\end{equation}

\subsection{Stretched ladder operators and chiral basis}

Introducing stretched bosonic operators in $x$ (and analogously in $y$) with $\eta=(\nu/\mu)^{1/4}$,
\begin{equation}
\hat{a}_{x} = \frac{1}{\sqrt{2}}\left(\eta\hat{X}_{0} + \frac{i}{\eta}\hat{P}_{x0}\right), \qquad
\hat{a}_{x}^{\dagger} = \frac{1}{\sqrt{2}}\left(\eta\hat{X}_{0} - \frac{i}{\eta}\hat{P}_{x0}\right),
\label{eq:appD_ax}
\end{equation}
inverts to
\begin{equation}
\hat{X}_{0} = \frac{\hat{a}_{x} + \hat{a}_{x}^{\dagger}}{\sqrt{2}\,\eta}, \qquad
\hat{P}_{x0} = \frac{\eta(\hat{a}_{x} - \hat{a}_{x}^{\dagger})}{\sqrt{2}\,i}.
\label{eq:appD_XP0}
\end{equation}
Using $[\hat{a}_{x}, \hat{a}_{x}^{\dagger}] = 1$ and $\hat{N}_{x} = \hat{a}_{x}^{\dagger}\hat{a}_{x}$, the $x$-sector becomes
\begin{equation}
\frac{\mu}{2}\hat{P}_{x0}^{2} + \frac{\nu}{2}\hat{X}_{0}^{2} = \left(\frac{\nu}{4\eta^{2}} - \frac{\mu\eta^{2}}{4}\right)\left(\hat{a}_{x}^{2} + \hat{a}_{x}^{\dagger 2}\right) + \left(\frac{\mu\eta^{2}}{4} + \frac{\nu}{4\eta^{2}}\right)\left(2\hat{N}_{x} + 1\right).
\label{eq:appD_x_sector}
\end{equation}
With $\eta^{2}=\sqrt{\nu/\mu}$ and $\Omega_{\mathrm{eff}}=\sqrt{\mu\nu}$, the squeezing terms cancel identically and summing both coordinates gives
\begin{equation}
\frac{\mu}{2}\hat{P}_{0}^{2} + \frac{\nu}{2}\hat{R}_{0}^{2} = \Omega_{\mathrm{eff}}\left(\hat{N}_{x} + \hat{N}_{y} + 1\right).
\label{eq:appD_sum_xy}
\end{equation}
Defining chiral ladder operators $\hat{a}_{R,L}=(\hat{a}_x\mp i\hat{a}_y)/\sqrt{2}$ with $\hat{N}_{x} + \hat{N}_{y} = \hat{N}_{R} + \hat{N}_{L}$ and $\hat{L}_{z} = \hat{N}_{R} - \hat{N}_{L}$ yields
\begin{equation}
\hat{h} = \left(\Omega_{\mathrm{eff}} - \omega_{L}\right)\hat{N}_{R} + \left(\Omega_{\mathrm{eff}} + \omega_{L}\right)\hat{N}_{L} + \Omega_{\mathrm{eff}} = \omega_{-}\hat{N}_{R} + \omega_{+}\hat{N}_{L} + \Omega_{\mathrm{eff}},
\label{eq:appD_h_diag}
\end{equation}
whose eigenvalues $E_{N_R,N_L}=\hbar\omega_0(\omega_- N_R + \omega_+ N_L + \Omega_{\mathrm{eff}})$ give Eq.~\eqref{eq:energy}.

\section{Heisenberg equations of motion in canonical variables}
\label{app:heis}

In dimensionless time $\tau=\omega_0 t$, the Heisenberg equation is $\dot{\hat{Q}}=i[\hat{h},\hat{Q}]$. From Eq.~\eqref{eq:appD_hcan}, using $[\hat{P}_{i0}^{2}, \hat{R}_{i0}] = -2i\hat{P}_{i0}$, $[\hat{L}_{z}, \hat{X}_{0}] = i\hat{Y}_{0}$, and $[\hat{L}_{z}, \hat{Y}_{0}] = -i\hat{X}_{0}$, the canonical velocities are
\begin{equation}
\dot{\hat{X}}_{0} = \mu\hat{P}_{x0} + \omega_{L}\hat{Y}_{0}, \qquad
\dot{\hat{Y}}_{0} = \mu\hat{P}_{y0} - \omega_{L}\hat{X}_{0}.
\label{eq:appF_vel}
\end{equation}
Similarly, $[\hat{R}_{i0}^{2}, \hat{P}_{i0}] = 2i\hat{R}_{i0}$, $[\hat{L}_{z}, \hat{P}_{x0}] = i\hat{P}_{y0}$, and $[\hat{L}_{z}, \hat{P}_{y0}] = -i\hat{P}_{x0}$ give
\begin{equation}
\dot{\hat{P}}_{x0} = -\nu\hat{X}_{0} + \omega_{L}\hat{P}_{y0}, \qquad
\dot{\hat{P}}_{y0} = -\nu\hat{Y}_{0} - \omega_{L}\hat{P}_{x0}.
\label{eq:appG_Pdot}
\end{equation}
Differentiating Eq.~\eqref{eq:appF_vel} and eliminating $\hat{P}_{x0},\hat{P}_{y0}$ via Eqs.~\eqref{eq:appF_vel} and \eqref{eq:appG_Pdot} produces
\begin{equation}
\ddot{\hat{X}}_{0} = -(\mu\nu - \omega_{L}^{2})\hat{X}_{0} + 2\omega_{L}\dot{\hat{Y}}_{0}, \qquad
\ddot{\hat{Y}}_{0} = -(\mu\nu - \omega_{L}^{2})\hat{Y}_{0} - 2\omega_{L}\dot{\hat{X}}_{0}.
\label{eq:appG_accel}
\end{equation}
Using $4\kappa^4 - 4\kappa^2 + \bar{\theta}\bar{\gamma} = 0$, the restoring coefficient simplifies to
\begin{equation}
\mu\nu - \omega_{L}^{2} = \left(\kappa^{2} - \frac{\bar{\theta}\bar{\gamma}}{4\kappa^{2}}\right)^{2} = 1 - \bar{\theta}\bar{\gamma} = D,
\label{eq:appH_K}
\end{equation}
yielding the coupled equations of motion
\begin{equation}
\ddot{\hat{X}}_{0} + D\hat{X}_{0} - (\bar{\theta} + \bar{\gamma})\dot{\hat{Y}}_{0} = 0, \qquad
\ddot{\hat{Y}}_{0} + D\hat{Y}_{0} + (\bar{\theta} + \bar{\gamma})\dot{\hat{X}}_{0} = 0,
\label{eq:appH_eom_lhs}
\end{equation}
which have the same form as Eq.~\eqref{eq:phys_accel} for the physical coordinates $(\tilde{X},\tilde{Y})$.

\end{document}